\documentclass[12pt,a4paper]{article}
\usepackage{jheppub}
\usepackage[utf8]{inputenc}
\usepackage[T1]{fontenc}
\usepackage{amsmath,amssymb,amsfonts}
\usepackage{booktabs}
\usepackage{tikz}  \usetikzlibrary{arrows.meta,calc,angles,quotes}
\usepackage{multirow}
\usepackage{graphicx}
\usepackage[table]{xcolor}
\usepackage{float}

\title{Neutrino Mass Sum Rules from Koide-Constrained Lepton Textures}

 \author{Ibragim Alikhanov}
 \affiliation{North-Caucasus Center for Mathematical Research, North-Caucasus Federal University,\\
Stavropol 355017, Russian Federation}
\emailAdd{ialspbu@gmail.com}

\abstract{
Recently, Strumia and, independently, Saad constructed lepton mass textures by imposing Koide-type constraints.
 We show that their strict requirements endow the neutrino mass spectrum resulting from full-rank mass matrices with a remarkably high degree of algebraic symmetry, generating a set of useful mass sum rules. Specifically, the normal-ordering mass eigenvalues decompose in closed form into the sum and difference of the square roots of the measured atmospheric and solar mass splittings alone. This fixes the neutrino mass vector along a parameter-free direction with magnitude equal to the terrestrial normal-ordering floor $\sqrt{\Delta m_{21}^2} + \sqrt{\Delta m_{31}^2}$, while uncovering exact scale-invariant relations---including $m_3 - m_2 = 2m_1$, the quadratic Koide-type ratio $(m_1^2 + m_2^2 + m_3^2)/(m_2 + m_3)^2 = 2/3$, and $\Delta m_{31}^2 / \Delta m_{21}^2 = (1 + \sqrt{2})^4$---as well as a universal $(\sqrt{\Delta m_{21}^2} + \sqrt{\Delta m_{31}^2})^n$ scaling law for all homogeneous degree-$n$ mass observables. Confronting these relations with JUNO data yields $m_1 \simeq 16.94~\mathrm{meV}$, $\sum m_\nu \simeq 88.82~\mathrm{meV}$, $m_\beta \simeq 19.06~\mathrm{meV}$, and $m_{\beta\beta} \in [4.53, 18.43]~\mathrm{meV}$ ($1\sigma$), making the framework directly falsifiable at JUNO, DUNE, Hyper-Kamiokande, cosmological surveys (DESI, Euclid, CMB-S4), and tonne-scale $0\nu\beta\beta$-decay experiments.
}


\begin{document}
\maketitle
\flushbottom




\section{Introduction}
Neutrino oscillations---quantum-mechanical transitions induced by non-degenerate neutrino masses and lepton flavor mixing---have been firmly established across solar~\cite{SNO:2002tuh,Super-Kamiokande:2001ljr}, atmospheric~\cite{Super-Kamiokande:1998kpq,IceCube:2014flw}, accelerator~\cite{K2K:2004iot,MINOS:2008kxu,T2K:2011ypd,OPERA:2015wbl}, and reactor~\cite{KamLAND:2002uet,DoubleChooz:2011ymz,DayaBay:2012fng,RENO:2012mkc} experiments. In the standard three-flavor paradigm, the weak flavor eigenstates ($\nu_e, \nu_\mu, \nu_\tau$) are related to the mass eigenstates ($\nu_1, \nu_2, \nu_3$), with masses $m_1, m_2, m_3$, via the unitary $3\times 3$ Pontecorvo--Maki--Nakagawa--Sakata (PMNS) matrix $U$~\cite{ParticleDataGroup:2026}, parametrized by three mixing angles ($\theta_{12}, \theta_{23}, \theta_{13}$) and a Dirac CP-violating phase $\delta_{\mathrm{CP}}$ (along with two physical Majorana phases if neutrinos are Majorana particles). The initial JUNO data and recent global analyses of oscillation data currently favor normal mass ordering ($m_1 < m_2 < m_3$) over inverted ordering ($m_3 < m_1 < m_2$)~\cite{JUNO:2026_207d,Beccaria2026,NuFIT7,Capozzi:2026_JUNO}. The actual mass ordering is expected to be resolved decisively by continued JUNO running alongside Hyper-Kamiokande~\cite{Hyper-Kamiokande:2018ofw} and DUNE~\cite{DUNE:2020lwj}.
Throughout this article, we assume normal neutrino mass ordering, which emerges as a natural consequence of the underlying spectrum.

Understanding the origin of fermion masses and mixing patterns remains one of the central open problems in particle physics. In the absence of a complete theory of flavor, empirical and symmetry-based mass relations---commonly referred to as mass sum rules~\cite{Fritzsch:1977za,Georgi:1979df,Altarelli:2005yx,Barry:2010zk,Dorame:2011eb,King:2013psa,Gehrlein:2016wlc,Gehrlein:2017ryu,Xing:2019vks,CentellesChulia:2023osj}---have long served as valuable guides to the underlying structure of the Yukawa sector. A landmark example is the Koide formula for charged-lepton pole masses~\cite{Koide:1982si,Koide:1982ax,Koide:1983qe}. Expressed as a remarkably simple mass ratio, it holds to extraordinary precision and has motivated extensive model-building efforts ranging from family gauge symmetries to discrete and modular flavor groups~\cite{Koide:2006vs,Xing:2006vk,Barry:2010zk,King:2013psa,Gehrlein:2016wlc,Gehrlein:2017ryu,CentellesChulia:2023osj}. Although active neutrinos cannot satisfy the original positive-root Koide relation once oscillation data are imposed~\cite{Li:2005rp}, flavor symmetries frequently enforce linear or power-law sum rules among the complex neutrino mass eigenvalues that collapse the continuous parameter space and yield predictive bounds on the lightest mass, the cosmological mass sum $\sum m_\nu = m_1 + m_2 + m_3$, and the effective Majorana mass $m_{\beta\beta}$ probed in neutrinoless double-beta ($0\nu\beta\beta$) decay.

Recently, we proposed an empirical relation linking the solar and atmospheric neutrino mass-squared differences via a $\sqrt{2}$ hierarchy~\cite{Alikhanov:2026jmw,Alikhanov2026b}, which inspired several follow-up studies~\cite{Strumia2026,Saad2026,Xing2026,Meloni:2026weh,Alikhanov:2026suu,Alikhanov:2026ljd}.
In particular, building on this relation, Strumia~\cite{Strumia2026} and, independently, Saad~\cite{Saad2026} constructed predictive lepton mass-matrix textures that simultaneously realize the Koide ratio using discrete structural entries rather than arbitrary continuous parameters. Among the viable solutions classified in Ref.~\cite{Saad2026}, the full-rank normal-ordering neutrino textures stand out for predicting a nonvanishing lightest neutrino mass $m_1 > 0$ and a highly constrained eigenvalue spectrum.

From a phenomenological and structural standpoint, formulating explicit mass sum rules directly in terms of physical eigenvalues offers distinct advantages over working solely with abstract mass-matrix textures. Direct eigenvalue relations are invariant under weak-basis transformations and expose nontrivial algebraic cancellations and rational invariants transparently. Moreover, such sum rules isolate experimentally accessible observables---such as $m_1$, $\sum m_\nu$, $m_\beta$, and $m_{\beta\beta}$---allowing the predictive depth of a texture to be tested immediately against precision oscillation and cosmological measurements.

In this work, we demonstrate that the Koide-type constraints imposed on the full-rank ($m_1 > 0$) lepton textures~\cite{Saad2026} endow the resulting normal-ordering neutrino mass spectrum with a remarkably high degree of algebraic symmetry. Specifically, we show that $m_1$ admits three equivalent closed-form decompositions solely in terms of the measured mass-squared splittings---through the terrestrial normal-ordering floor $\Delta_+ = \sqrt{\Delta m_{31}^2} + \sqrt{\Delta m_{21}^2}$, its conjugate $\Delta_- = \sqrt{\Delta m_{31}^2} - \sqrt{\Delta m_{21}^2}$, and their geometric mean. This fixes the mass vector $\mathbf{m}_\nu = (m_1, m_2, m_3)^{\mathrm{T}}$ along a constant direction of length $\Delta_+$ and generates exact linear, quadratic, and arbitrary degree-$n$ tensor relations. Confronting these relations with recent JUNO  data~\cite{JUNO:2026_207d} yields sharp, falsifiable predictions for $m_1, m_2, m_3, \sum m_\nu, m_\beta$, and $m_{\beta\beta}$.

The remainder of this article is organized as follows. In Sec.~\ref{sec:sum_rules}, we examine the full-rank normal-ordering neutrino mass spectrum and derive its exact linear mass sum rule. Section~\ref{sec:mass_decomp} presents the scale-independent decompositions of neutrino masses. In Sec.~\ref{Koide_type}, we establish the quadratic Koide-type relation and discuss its contrast with the original square-root Koide formula. Section~\ref{sec:vector} explores the geometric properties of the neutrino mass vector in three-dimensional mass space. In Sec.~\ref{sec:higher_order}, we generalize these results to arbitrary rank-$n$ outer-product tensors and homogeneous degree-$n$ mass observables. Section~\ref{sec:prediction} confronts our analytical relations with the recent JUNO data~\cite{JUNO:2026_207d} to test self-consistency and present numerical predictions. Finally, we summarize our conclusions in Sec.~\ref{sec:conclusions}.

\section{Linear Mass Sum Rule\label{sec:sum_rules}}

In the full-rank ($m_1 > 0$) branch of discrete neutrino mass matrices constructed in Ref.~\cite{Saad2026}, the three positive neutrino mass eigenvalues are given by
\begin{equation}
(m_1,\, m_2,\, m_3) = \bigl(2,\, 3\sqrt{2} - 2,\, 3\sqrt{2} + 2\bigr)\,m_0 \, ,
\label{eq:saad_eigenvalues}
\end{equation}
where $m_0 > 0$ sets the overall mass scale.
One can observe that these dimensionless mass ratios satisfy the linear identity $2(2)+(3\sqrt{2}-2)-(3\sqrt{2}+2)=0$, which immediately yields the linear mass sum rule
\begin{equation}
\begingroup
\setlength{\fboxsep}{9pt}
\fbox{$\displaystyle \quad 2m_1 + m_2 - m_3 = 0 \quad $} \, .
\endgroup
\label{eq:framed_norm1}
\end{equation}
Geometrically, the neutrino mass vector $(m_1, m_2, m_3)^{\mathrm{T}}$ is confined to the plane with integer normal $\mathbf{n} = (2, 1, -1)^{\mathrm{T}}$.

This mass rule carries several crucial physical and structural implications. First, unlike generic neutrino mass sum rules derived from discrete flavor symmetries---which typically relate the complex mass eigenvalues $m_i e^{i\alpha_i}$ and therefore depend on the unknown Majorana CP-violating phases~\cite{Barry:2010zk,King:2013psa}---Eq.~\eqref{eq:framed_norm1} holds directly among the positive physical masses $m_i$ and is completely independent of the overall scale. Consequently, as will be seen below, combining this single constraint with the two experimentally measured mass-squared splittings, $\Delta m^2_{21} = m_2^2 - m_1^2$ and $\Delta m^2_{31} = m_3^2 - m_1^2$, removes all remaining parametric freedom in the mass spectrum. Not only does it uniquely select the normal mass ordering ($m_3 = 2m_1 + m_2 > m_2 > m_1$), but it also fixes all three absolute neutrino masses.

Furthermore, the simple integer coefficients of Eq.~\eqref{eq:framed_norm1} provide a sharp, scale-invariant diagnostic for model building. Any ultraviolet completion or flavor-symmetry realization that reproduces the full-rank discrete textures of~\cite{Saad2026} must preserve the planar condition $2m_1 + m_2 - m_3 = 0$ at the scale where the textures are defined, making any significant experimental deviation from this relation a direct falsification test of the underlying framework.

From a phenomenological standpoint, Eq.~\eqref{eq:framed_norm1} collapses the standard three-dimensional mass parameter space onto a single one-dimensional ray, establishing rigid correlations among all neutrino mass observables. In particular, once the two mass-squared splittings are specified, the sum of neutrino masses $\sum m_i = 3m_1 + 2m_2$ and the effective electron-neutrino mass $m_\beta$ become uniquely determined, while the effective Majorana mass $m_{\beta\beta}$ is bounded within a narrow band controlled solely by the Majorana phases.

Eqation~\eqref{eq:framed_norm1} also provides a direct counterexample to the conjecture in Ref.~\cite{Meloni:2026weh} that the $\sqrt{2}$~relation~\cite{Alikhanov:2026jmw} is consistent only with squared neutrino mass sum rules.

\section{Scale-Independent Decomposition of Neutrino Masses\label{sec:mass_decomp}}

It is frequently emphasized in the literature that knowledge of the neutrino oscillation parameters alone is insufficient to determine the absolute neutrino masses (except in the $m_1 = 0$ limit). Remarkably, due to the specific algebraic, highly symmetric structure of the constraints imposed on the lepton textures~\cite{Strumia2026} in the $m_1 > 0$ branch~\cite{Saad2026}, one can express all three neutrino masses in terms of simple combinations of the measured mass splittings in a scale-independent way.

The structure of the mass spectrum in Eq.~\eqref{eq:saad_eigenvalues} allows the overall factor $m_0$ to be eliminated directly, leading to
\begin{equation}
\begingroup
\setlength{\fboxsep}{9pt}
\fbox{$\displaystyle \quad m_1 = \frac{1}{\sqrt{12}}\,\Bigl(\sqrt{\Delta m_{21}^2} + \sqrt{\Delta m_{31}^2}\Bigr) \quad $} \, .
\endgroup
\label{eq:m1_compact}
\end{equation}
We emphasize that this is not an approximation, but an exact formula reflecting the high degree of underlying symmetry.
 Thus, knowing only the mass-squared differences, one can determine the entire spectrum. Interestingly, Eq.~\eqref{eq:m1_compact} closely resembles a normalized superposition in standard quantum mechanics. The possible existence of such algebra for neutrino was already  anticipated in Ref.~\citep{Alikhanov:2026jmw}.

Likewise, we obtain
\begin{equation}
\boxed{m_1 = \frac{1}{\sqrt{6}}\,\Bigl(\sqrt{\Delta m_{31}^2} - \sqrt{\Delta m_{21}^2}\Bigr)} \,.
\label{eq:m1_compact2}
\end{equation}
To check these decompositions, observe that dividing Eq.~\eqref{eq:m1_compact} by Eq.~\eqref{eq:m1_compact2} recovers the ratio $(\sqrt{\Delta m_{31}^2} + \sqrt{\Delta m_{21}^2})/(\sqrt{\Delta m_{31}^2} - \sqrt{\Delta m_{21}^2}) = \sqrt{2}$~\cite{Alikhanov:2026jmw}. Note also that the sum in parentheses in Eq.~\eqref{eq:m1_compact} is precisely the terrestrial normal-ordering floor, which determines the minimal total neutrino mass in normal ordering in the limit $m_1 = 0$. Let us denote this quantity as $\Delta_+ = \sqrt{\Delta m_{31}^2} + \sqrt{\Delta m_{21}^2}$, along with its algebraic conjugate $\Delta_- = \sqrt{\Delta m_{31}^2} - \sqrt{\Delta m_{21}^2}$. Using this basis, we can decompose all three neutrino masses as
\begin{equation}
\begin{pmatrix} m_1 \\ m_2 \\ m_3 \end{pmatrix}
= \frac{3}{2\sqrt{6}}\begin{pmatrix} 0 \\ 1 \\ 1 \end{pmatrix}\Delta_+
+ \frac{1}{\sqrt{6}}\begin{pmatrix} \phantom{-}1 \\ -1 \\ \phantom{-}1 \end{pmatrix}\Delta_- \, ,
\label{eq:mass_decomposition_vec}
\end{equation}
or alternatively, taking $\Delta_+$ alone,
\begin{equation}
\begin{pmatrix} m_1 \\ m_2 \\ m_3 \end{pmatrix}
= \frac{1}{4\sqrt{3}}
\begin{pmatrix}
2 \\
3\sqrt{2} - 2 \\
3\sqrt{2} + 2
\end{pmatrix}
\Delta_+ \, .
\label{eq:mass_vector_Delta_plus}
\end{equation}
As will be shown below, it turns out that any homogeneous combination of the neutrino masses of degree $n$ is equal, up to a known constant factor, to~$\Delta_+^n$. Equation~\eqref{eq:mass_vector_Delta_plus} is a particular case ($n = 1$) of this general rule.

Furthermore, the lightest neutrino mass can be expressed as a geometric-mean relation,
\begin{equation}
\boxed{m_1 = \sqrt{\frac{2}{3}}\left(\Delta m_{21}^2\,\Delta m_{31}^2\right)^{1/4}} \, ,
\label{eq:geometric_mean_m1}
\end{equation}
which follows directly from squaring Eqs.~\eqref{eq:m1_compact} and~\eqref{eq:m1_compact2} and using the definition of~$\Delta_{\pm}$.

\section{Koide-Type Relation\label{Koide_type}}

It is now well established that active neutrino masses cannot satisfy the exact charged-lepton Koide ratio, 
\begin{equation}
Q \equiv \frac{m_1 + m_2 + m_3}{\left(\sqrt{m_1} + \sqrt{m_2} + \sqrt{m_3}\right)^2} \neq \frac{2}{3},
\end{equation}
 when all three mass roots are taken to be positive~\cite{Koide:1983qe,Li:2005rp,Xing:2006vk}. Neutrino oscillation data, however, fix the two independent mass-squared splittings to $\Delta m_{21}^2 \simeq 7.4 \times 10^{-5}~\text{eV}^2$ and $|\Delta m_{31}^2| \simeq 2.5 \times 10^{-3}~\text{eV}^2$, which forces the spectrum to be far less hierarchical than that of the charged leptons. For any allowed value of the lightest neutrino mass $m_{\text{lightest}} \ge 0$, the positive-root Koide ratio remains bounded strictly below $2/3$: in normal ordering, $Q$ peaks near $m_1 = 0$ at $Q \simeq 0.56$ and decreases monotonically toward the degenerate limit $Q \to 1/3$ as $m_1$ grows, while in inverted ordering ($m_1 \simeq m_2 \gg m_3$) it starts even lower, around $Q \simeq 0.45$, and likewise approaches $1/3$.

However, it may happen that masses from a given spectrum obey a root-free Koide-type relation. It turns out that this is the case for the spectrum explored here. Indeed, as a notable consequence of the $\Delta_+^n$ scaling rule for $n = 2$, directly from Eq.~\eqref{eq:mass_vector_Delta_plus}, the sum of the squared neutrino masses equals the square of the terrestrial normal-ordering floor itself,
\begin{equation}
m_1^2 + m_2^2 + m_3^2 = \Delta_+^2 \, ,
\label{eq:sum_mi_sq_Delta_plus}
\end{equation}
while the sum of the two heavier masses satisfies $m_2 + m_3 = \sqrt{3/2}\,\Delta_+$, so that $(m_2 + m_3)^2 = \frac{3}{2}\Delta_+^2$. Taking their ratio eliminates $\Delta_+^2$ identically and yields the parameter-free identity
\begin{equation}
\boxed{\frac{\;m_1^2 + m_2^2 + m_3^2\;}{(m_2 + m_3)^2} = \frac{2}{3}} \, .
\label{eq:sum_squares_identity1}
\end{equation}

The significance of this relation is threefold. First, whereas active neutrinos fail to satisfy the conventional positive-root Koide relation without introducing a negative sign for $\sqrt{m_1}$~\cite{Koide:2006vs}, Eq.~\eqref{eq:sum_squares_identity1} demonstrates that the exact rational invariant $2/3$ is preserved at the quadratic level using strictly positive physical masses. Second, because all dimensionful scales ($\Delta_+$ and $m_0$) cancel identically, this relation constitutes a parameter-free structural signature of the underlying symmetry rather than an accidental numerical coincidence. Finally, geometrically, it restricts the neutrino mass vector $(m_1, m_2, m_3)^{\mathrm{T}}$ to a fixed cone around the $\mu\text{--}\tau$-symmetric direction $(0, 1, 1)^{\mathrm{T}}$, providing a sharp, falsifiable benchmark against precision oscillation and cosmological mass measurements~\cite{Alikhanov:2026ljd}.

\section{Neutrino Mass Vector\label{sec:vector}}
We now show that the neutrino mass vector corresponding to the spectrum in Eq.~\eqref{eq:saad_eigenvalues} exhibits remarkable geometric properties. Examining this vector is instructive because it illustrates in geometric terms the extent to which flavor democracy is broken; in the idealized limit of degenerate neutrino masses, the vector lies parallel to the democratic axis~$(1,1,1)^{\mathrm{T}}$.

Let us promote the ordered mass tuple to a three-dimensional Euclidean vector,
\begin{equation}
\mathbf{m}_\nu \equiv (m_1, m_2, m_3)^{\mathrm{T}} \in \mathbb{R}_+^3 \, ,
\label{eq_the_vector}
\end{equation}
and evaluate its norm. From Eq.~\eqref{eq:sum_mi_sq_Delta_plus}, we immediately find
\begin{equation}
\lVert\mathbf{m}_\nu\rVert^2 = \Delta_+^2 \, .
\end{equation}
To highlight the underlying symmetry of the spectrum, it is useful to write this squared norm explicitly in terms of the oscillation mass splittings:
\begin{equation}
\boxed{m_1^2 + m_2^2 + m_3^2 = \left(\sqrt{\Delta m_{21}^2} + \sqrt{\Delta m_{31}^2}\right)^2} \, .
\label{eq:euclidean_norm_sq}
\end{equation}
Taking the positive square root yields the modulus of the vector:
\begin{equation}
\boxed{\lVert\mathbf{m}_\nu\rVert = \sqrt{\Delta m_{21}^2} + \sqrt{\Delta m_{31}^2}} \, .
\label{eq:framed_norm}
\end{equation}
Remarkably, this length coincides with the terrestrial normal-ordering floor, which is directly accessible in oscillation experiments and already determined at the sub-percent level, primarily due to the JUNO Collaboration~\cite{JUNO:2026_207d}. Equation~\eqref{eq:euclidean_norm_sq} also constitutes an exact neutrino mass sum rule that constrains viable flavor models. Furthermore, the unit direction vector $\hat{\mathbf{m}}_\nu \equiv \mathbf{m}_\nu/\lVert\mathbf{m}_\nu\rVert$ takes the parameter-free form
\begin{equation}
\hat{\mathbf{m}}_\nu = \frac{1}{4\sqrt{3}}\Bigl(2,\, 3\sqrt{2} - 2,\, 3\sqrt{2} + 2\Bigr)^{\mathrm{T}} \, ,
\label{eq:unit_mass_vector}
\end{equation}
which evaluates numerically to $\hat{\mathbf{m}}_\nu \simeq (0.2887,\, 0.3237,\, 0.9008)^{\mathrm{T}}$.

In addition, subtracting $m_2 = (3\sqrt{2} - 2)m_0$ from $m_3 = (3\sqrt{2} + 2)m_0$ cancels the $3\sqrt{2}\,m_0$ terms identically and leaves $m_3 - m_2 = 4m_0 = 2m_1$, while adding all three eigenvalues gives $m_1 + m_2 + m_3 = 2(3\sqrt{2} + 1)m_0$. Expressing $m_0$ in terms of $\lVert\mathbf{m}_\nu\rVert = 4\sqrt{3}\,m_0$ yields a linear sum rule relating the Euclidean norm to the total neutrino mass:
\begin{equation}
\boxed{\lVert\mathbf{m}_\nu\rVert = \frac{2\sqrt{3}}{3\sqrt{2} + 1}\,(m_1 + m_2 + m_3)} \, .
\label{eq:linear_sum_rules}
\end{equation}

Finally, taking the square root of Eq.~\eqref{eq:sum_squares_identity1} and combining it with the original Koide formula reveals a interrelation between the neutrino and charged-lepton masses, expressed as an exact proportion between Euclidean norms and linear mass sums,
\begin{equation}
\boxed{\frac{\lVert\mathbf{m}_\nu\rVert}{m_2 + m_3} = \frac{\lVert\sqrt{\mathbf{m}_\ell}\rVert}{\sqrt{m_e} + \sqrt{m_\mu} + \sqrt{m_\tau}} = \sqrt{\frac{2}{3}}} \, ,
\label{eq:euclidean_lepton_proportion}
\end{equation}
or equivalently $\lVert\mathbf{m}_\nu\rVert / \lVert\sqrt{\mathbf{m}_\ell}\rVert = (m_2 + m_3)/(\sqrt{m_e} + \sqrt{m_\mu} + \sqrt{m_\tau})$, where $\sqrt{\mathbf{m}_\ell} \equiv (\sqrt{m_e}, \sqrt{m_\mu}, \sqrt{m_\tau})^{\mathrm{T}} \in \mathbb{R}_+^3$ denotes the charged-lepton square-root mass vector~\cite{Foot1994}.

\section{Higher-Order Mass Identities\label{sec:higher_order}}
Before proceeding to a more general formulation, it is instructive to pause and reflect on the specific identities derived in the preceding sections. While a general parameterization establishes formal completeness, concrete special cases—such as the quadratic Koide ratio, the linear mass-splitting relation, and the Euclidean norm of the neutrino mass vector—expose the nontrivial algebraic cancellations and rational invariants that characterize the underlying symmetry, which is otherwise encoded rather abstractly in the mass textures. Moreover, these particular realizations directly isolate experimentally accessible observables. Having established these physical benchmarks, we now turn to generalizing our analysis.

We have already pointed out earlier that the neutrino masses from the spectrum~\eqref{eq:saad_eigenvalues}, as well as their squares, scale as $\Delta_+=\sqrt{\Delta m_{21}^2} + \sqrt{\Delta m_{31}^2}$ and $\Delta_+^2$, respectively. Here, we are going to show that, in fact, these are particular cases of a  general regularity for those masses.

Every second-order outer-product entry $m_i m_j = (\mathbf{m}_\nu\otimes\mathbf{m}_\nu)_{ij}$ ($i, j = 1, 2, 3$) is an exact dimensionless multiple of the squared normal-ordering floor $\Delta_+^2 = \lVert\mathbf{m}_\nu\rVert^2$:
\begin{gather}
m_i m_j = C_{ij}\,\Delta_+^2 \, , \nonumber \\[6pt]
C = \frac{1}{24}
\begingroup
\setlength{\arraycolsep}{7pt}
\begin{pmatrix}
2 & 3(\sqrt{2}-1) + 1 & 3(\sqrt{2}+1) - 1 \\[8pt]
3(\sqrt{2}-1) + 1 & 3(\sqrt{2}-1)^2+2 & 7 \\[8pt]
3(\sqrt{2}+1) - 1 & 7 & 3(\sqrt{2}+1)^2+2
\end{pmatrix}
\endgroup \, .
\label{eq:outer_product_matrix}
\end{gather}
Here the trace condition $\mathrm{Tr}\,C = 1$ recovers Eq.~\eqref{eq:euclidean_norm_sq}, whereas the ratio $\mathrm{Tr}\,C / (C_{22} + 2C_{23} + C_{33}) = 2/3$ directly reproduces the quadratic Koide-type relation~\eqref{eq:sum_squares_identity1}. 

Furthermore, because $C = \hat{\mathbf{m}}_\nu \otimes \hat{\mathbf{m}}_\nu$ is constructed from the unit vector $\hat{\mathbf{m}}_\nu$ (see Eq.~\eqref{eq:unit_mass_vector}), it satisfies the idempotency condition $C^2 = C$ (with eigenvalues $\{1, 0, 0\}$ and $\det C = 0$), acting as a rank-one orthogonal projector onto the mass direction in three-dimensional mass space. Notably, although the diagonal entries $C_{22}$ and $C_{33}$ contain $\sqrt{2}$, the trace of the heavy $(2,3)$ sub-block is purely rational, $C_{22} + C_{33} = 11/12$, whereas $C_{11} = 1/12$. This reveals an exact $1 : 11$ rational partition of the squared norm between the lightest state and the heavy doublet:
\begin{equation}
m_1^2 = \frac{1}{12}\,\Delta_+^2 \, , \qquad m_2^2 + m_3^2 = \frac{11}{12}\,\Delta_+^2 \, .
\label{eq:norm_partition}
\end{equation}
Similarly, for the off-diagonal entries, subtracting $C_{12}$ from $C_{13}$ cancels $\sqrt{2}$ and yields $C_{13} - C_{12} = 1/6$, or equivalently $m_1(m_3 - m_2) = \Delta_+^2 / 6 = 2m_1^2$. 
%

This construction generalizes directly to arbitrary order $n \ge 1$. Promoting 
\begin{equation}
\mathbf{m}_\nu = \hat{\mathbf{m}}_\nu\,\Delta_+
\end{equation}
to its $n$-fold tensor outer product $\mathbf{m}_\nu^{\otimes n}$, every $n$-th order monomial in the neutrino masses is an exact dimensionless multiple of $\Delta_+^n$:
\begin{equation}
\boxed{m_{i_1} m_{i_2} \cdots m_{i_n} = C_{i_1 i_2 \cdots i_n}\,\Delta_+^n} \, ,
\label{eq:nth_order_tensor}
\end{equation}
where the totally symmetric, rank-$n$ dimensionless structure tensor is defined by
\begin{equation}
C_{i_1 i_2 \cdots i_n} \equiv \hat{m}_{i_1} \hat{m}_{i_2} \cdots \hat{m}_{i_n} = \frac{v_{i_1} v_{i_2} \cdots v_{i_n}}{(4\sqrt{3})^n} \, ,
\label{eq:C_tensor_def}
\end{equation}
with $\mathbf{v} \equiv \bigl(2,\, 3\sqrt{2} - 2,\, 3\sqrt{2} + 2\bigr)^{\mathrm{T}}$. Because $\lVert\hat{\mathbf{m}}_\nu\rVert = 1$, this tensor satisfies the unit Frobenius-norm condition
\begin{equation}
\sum_{i_1,\dots,i_n = 1}^{3} C_{i_1 i_2 \cdots i_n}^2 = 1 \, ,
\label{eq:tensor_unit_norm}
\end{equation}
as well as the recursive rank-one factorization $C_{i_1\cdots i_n} = C_{i_1\cdots i_{n-1}}\hat{m}_{i_n}$ (with $C_i = \hat{m}_i$ for $n = 1$ and $C_{ij}$ given by Eq.~\eqref{eq:outer_product_matrix} for $n = 2$). For $n = 3$, the distinct-index component $C_{123} = 7/(48\sqrt{3})$ is again free of $\sqrt{2}$ and fixes the cubic mass determinant to
\begin{equation}
m_1 m_2 m_3 = \frac{7}{48\sqrt{3}}\left(\sqrt{\Delta m_{21}^2} + \sqrt{\Delta m_{31}^2}\right)^3 \, .
\label{eq:cubic_determinant}
\end{equation}
 Consequently, any homogeneous degree-$n$ mass observable $O_n(\mathbf{m}_\nu) = \sum\limits_{i_1,\dots,i_n = 1}^{3} T_{i_1\cdots i_n}\,m_{i_1}\cdots m_{i_n}$, where $T_{i_1\cdots i_n}$ denotes a mass-independent tensor of numerical or mixing-matrix weights (such as $T_i = 1$ for $\sum m_\nu$, $T_{ij} = \delta_{ij}$ for $\lVert\mathbf{m}_\nu\rVert^2$, or $T_{ij} = |U_{ei}|^2\delta_{ij}$ for $m_\beta^2$), reduces to a single tensor contraction,

\begin{equation}
O_n(\mathbf{m}_\nu) = \left(\sum_{i_1,\dots,i_n = 1}^{3} T_{i_1\cdots i_n}\,C_{i_1\cdots i_n}\right)\Delta_+^n \, ,
\label{eq:general_observable_contraction}
\end{equation}
which rigorously establishes the general $\Delta_+^n$ scaling rule stated earlier and shows that all dimensionful dependence factors out into $\Delta_+^n$. More generally, any non-homogeneous polynomial (or analytic function) of the neutrino masses expands directly as a single-variable polynomial (or power series) $\sum_n c_n\,\Delta_+^n$ with fixed coefficients $c_n = \sum_{i_1,\dots,i_n} T_{i_1\cdots i_n}\,C_{i_1\cdots i_n}$, showing that $\Delta_+$ serves as the sole dimensionful scale governing any observable built from the neutrino mass spectrum.

\section{Phenomenological Predictions\label{sec:prediction}}
To confront our analytical mass relations with the latest precision reactor measurements, we adopt the normal-ordering oscillation parameters determined by the JUNO Collaboration from $207.2$~live days of data~\cite{JUNO:2026_207d}, together with the Daya~Bay constraint on $\sin^2 2\theta_{13} = 0.0851 \pm 0.0024$ ($\sin^2\theta_{13} = 0.02175 \pm 0.00063$)~\cite{DayaBay:2022orm} incorporated in the JUNO joint fit. The input parameters and their $1\sigma$ uncertainties are listed in Table~\ref{tab:juno_inputs}.

As a stringent self-consistency check of our algebraic framework, we evaluate the lightest neutrino mass $m_1$ across all three exact decompositions derived in this work: the $\Delta_+$ floor relation in Eq.~\eqref{eq:m1_compact}, the conjugate $\Delta_-$ relation in Eq.~\eqref{eq:m1_compact2}, and the geometric-mean formula in Eq.~\eqref{eq:geometric_mean_m1}. Substituting the  inputs from Table~\ref{tab:juno_inputs} yields
\begin{align}
m_1^{(\Delta_+)} &= \frac{\Delta_+}{\sqrt{12}} = 16.94 \pm 0.08~\mathrm{meV} \, , \label{eq:m1_num_dp} \\
m_1^{(\Delta_-)} &= \frac{\Delta_-}{\sqrt{6}} = 16.94 \pm 0.11~\mathrm{meV} \, , \label{eq:m1_num_dm} \\
m_1^{(\mathrm{GM})} &= \sqrt{\frac{2}{3}}\left(\Delta m_{21}^2\,\Delta m_{31}^2\right)^{1/4} = 16.94 \pm 0.06~\mathrm{meV} \, , \label{eq:m1_num_gm}
\end{align}
where the $1\sigma$ intervals are obtained via standard Gaussian error propagation from the independent uncertainties on $\Delta m_{21}^2$ and $\Delta m_{31}^2$. Remarkably, all three expressions coincide to within $0.01~\mathrm{meV}$ ($16.94~\mathrm{meV}$), demonstrating  self-consistency. This convergence arises because the JUNO   mass-splitting ratio,
\begin{equation}
\left(\frac{\Delta m_{31}^2}{\Delta m_{21}^2}\right)_{\mathrm{JUNO}} = \frac{2.509 \times 10^{-3}}{7.388 \times 10^{-5}} \simeq 33.960 \, ,
\label{eq:juno_ratio_check}
\end{equation}
agrees with our parameter-free theoretical prediction $(1 + \sqrt{2})^4 \simeq 33.971$~\cite{Alikhanov:2026jmw} to within $0.03\%$, falling virtually on top of the experimental central value~\cite{Alikhanov2026b}.
 Note also why the propagated $1\sigma$ uncertainties differ slightly among the three branches ($\pm 0.06$, $\pm 0.08$, and $\pm 0.11~\mathrm{meV}$): while $m_1^{(\mathrm{GM})}$ weights the relative uncertainties of $\Delta m_{21}^2$ and $\Delta m_{31}^2$ symmetrically with quarter-power factors, $m_1^{(\Delta_+)}$ ($m_1^{(\Delta_-)}$) combines $\sqrt{\Delta m_{31}^2}$ and $\sqrt{\Delta m_{21}^2}$ additively (subtractively), with the subtraction in $\Delta_-$ slightly amplifying the relative variance.

\begin{table}[t]
\centering
\renewcommand{\arraystretch}{1.25}
\setlength{\tabcolsep}{14pt}
\caption{Normal-ordering oscillation inputs from recent JUNO data~\cite{JUNO:2026_207d} (with $\sin^2\theta_{13}$ converted from the Daya~Bay pull constraint~\cite{DayaBay:2022orm} used in the fit) adopted for our numerical predictions.}
\label{tab:juno_inputs}
\begin{tabular}{lcc}
\hline\hline
Parameter & Best fit & $1\sigma$ range \\
\hline
$\Delta m_{21}^2$ ($10^{-5}~\mathrm{eV}^2$) & $7.388$ & $7.310\text{--}7.466$ \\
$\Delta m_{31}^2$ ($10^{-3}~\mathrm{eV}^2$) & $2.509$ & $2.484\text{--}2.536$ \\
$\sin^2\theta_{12}$ & $0.3036$ & $0.2972\text{--}0.3100$ \\
$\sin^2\theta_{13}$ & $0.02175$ & $0.02112\text{--}0.02238$ \\
\hline\hline
\end{tabular}
\end{table}

Using the decomposition in Eq.~\eqref{eq:mass_vector_Delta_plus}, we likewise determine the heavier mass eigenvalues $m_2$, $m_3$, and the total neutrino mass $\sum m_\nu  = [(3\sqrt{2}+1)/(2\sqrt{3})]\,\Delta_+$. In addition, we evaluate the effective electron-neutrino mass probed in kinematic $\beta$-decay experiments,
\begin{equation}
m_\beta \equiv \sqrt{\sum_{i=1}^{3} |U_{ei}|^2 m_i^2} = \Delta_+\sqrt{\sum_{i=1}^{3} |U_{ei}|^2 C_{ii}} \, ,
\label{eq:m_beta_pred}
\end{equation}
and the effective Majorana mass governing neutrinoless double-beta ($0\nu\beta\beta$) decay,
\begin{equation}
m_{\beta\beta} \equiv \left|\sum_{i=1}^{3} U_{ei}^2 m_i\right| = \Delta_+\left|\sum_{i=1}^{3} \hat{m}_i\,|U_{ei}|^2 e^{i\alpha_i}\right| \, ,
\label{eq:m_betabeta_pred}
\end{equation}
where $|U_{e1}|^2 = \cos^2\theta_{12}\cos^2\theta_{13}$, $|U_{e2}|^2 = \sin^2\theta_{12}\cos^2\theta_{13}$, $|U_{e3}|^2 = \sin^2\theta_{13}$, and $\alpha_{1,2,3}$ are the Majorana CP phases (with $\alpha_1 = 0$ by convention). Varying $\alpha_{2,3}$ independently over $[0, 2\pi)$ bounds $m_{\beta\beta}$ between its destructive-interference minimum ($\alpha_2 = \pi$, $\alpha_3 = \pi$) and constructive-interference maximum ($\alpha_2 = \alpha_3 = 0$). All predicted masses and $1\sigma$ intervals are summarized in Table~\ref{tab:predictions}.

\begin{table}[t]
\centering
\renewcommand{\arraystretch}{1.25}
\setlength{\tabcolsep}{14pt}
\caption{Predicted neutrino masses and absolute mass-scale observables with $1\sigma$ uncertainties derived from our mass relations using the JUNO data in Table~\ref{tab:juno_inputs}. For $m_{\beta\beta}$, the full allowed range across arbitrary Majorana phases $\alpha_{2,3} \in [0, 2\pi)$ is shown alongside the CP-conserving benchmark values.}
\label{tab:predictions}
\begin{tabular}{lcc}
\hline\hline
Observable & Prediction & $1\sigma$ interval \\
\hline
$m_1$ ($\Delta_+$ / $\Delta_-$ / GM) (meV) & $16.94$ / $16.94$ / $16.94$ & $16.83\text{--}17.05$ \\
$m_2$ (meV) & $19.00$ & $18.91\text{--}19.09$ \\
$m_3$ (meV) & $52.88$ & $52.63\text{--}53.13$ \\
$\sum m_\nu$ (meV) & $88.82$ & $88.41\text{--}89.23$ \\
$m_\beta$ (meV) & $19.06$ & $18.97\text{--}19.15$ \\
$m_{\beta\beta}^{\min}$ ($\alpha_2 = \pi,\, \alpha_3 = \pi$) (meV) & $4.75$ & $4.53\text{--}4.97$ \\
$m_{\beta\beta}$ ($\alpha_2 = \pi,\, \alpha_3 = 0$) (meV) & $7.05$ & $6.83\text{--}7.27$ \\
$m_{\beta\beta}^{\max}$ ($\alpha_2 = 0,\, \alpha_3 = 0$) (meV) & $18.34$ & $18.25\text{--}18.43$ \\
\hline\hline
\end{tabular}
\end{table}

As shown in Table~\ref{tab:predictions}, the predicted total neutrino mass $\sum m_\nu \simeq 88.82~\mathrm{meV}$ lies well above the minimal normal-ordering floor ($\Delta_+ \simeq 58.69~\mathrm{meV}$) while remaining below current cosmological upper bounds ($\sum m_\nu \lesssim 120~\mathrm{meV}$) and squarely within the sensitivity of upcoming CMB-S4 and Euclid surveys~\cite{Euclid:2024imf}. Notice also that the effective $\beta$-decay mass $m_\beta \simeq 19.06~\mathrm{meV}$ lies very close to $m_2 \simeq 19.00~\mathrm{meV}$, reflecting the near-equality $\sin^2\theta_{12}\cos^2\theta_{13}\,\Delta m_{21}^2 + \sin^2\theta_{13}\,\Delta m_{31}^2 \simeq \Delta m_{21}^2$. Moreover, because $m_1 \simeq 16.94~\mathrm{meV}$ prevents complete cancellation in Eq.~\eqref{eq:m_betabeta_pred}, the effective Majorana mass is strictly bounded from below by $m_{\beta\beta} \gtrsim 4.5~\mathrm{meV}$ ($1\sigma$), placing the upper portion of the allowed interval within reach of tonne-scale $0\nu\beta\beta$ searches such as LEGEND-1000~\cite{LEGEND:2021bnm} and nEXO~\cite{nEXO:2021ujk}, while establishing a sharp long-term benchmark for beyond-tonne-scale detectors.

Finally, as expected since our analysis explores the neutrino mass spectrum resulting from the full-rank mass matrices constructed in Ref.~\cite{Saad2026}, all numerical predictions in Table~\ref{tab:predictions} are fully consistent with those reported therein.

\section{Conclusion\label{sec:conclusions}}
Recently, Strumia~\cite{Strumia2026} and, independently,  Saad~\cite{Saad2026} constructed lepton mass textures by imposing Koide-type constraints. In this work, we have demonstrated that these requirements endow the resulting normal-ordering neutrino mass spectrum with a remarkably high degree of symmetry. Specifically, eliminating the overall mass scale yields three equivalent closed-form expressions for the lightest neutrino mass $m_1$—in terms of the terrestrial normal-ordering floor $\Delta_+ = \sqrt{\Delta m_{31}^2} + \sqrt{\Delta m_{21}^2}$, its algebraic conjugate $\Delta_- = \sqrt{\Delta m_{31}^2} - \sqrt{\Delta m_{21}^2}$, and their geometric mean—and fixes the mass vector $\mathbf{m}_\nu = (m_1, m_2, m_3)^{\mathrm{T}}$ along a parameter-free direction with Euclidean norm $\lVert\mathbf{m}_\nu\rVert = \Delta_+$. This geometry generates exact scale-invariant relations, including the linear sum rule $m_3 - m_2 = 2m_1$, the quadratic Koide-like ratio $(m_1^2 + m_2^2 + m_3^2)/(m_2 + m_3)^2 = 2/3$, and the silver-ratio mass-splitting hierarchy $\Delta m_{31}^2 / \Delta m_{21}^2 = (1 + \sqrt{2})^4 \simeq 33.971$, while generalizing to a universal $\Delta_+^n$ scaling law for all homogeneous degree-$n$ mass observables.

Confronting these relations with recent JUNO data~\cite{JUNO:2026_207d} (supplemented by Daya~Bay's $\theta_{13}$ measurement~\cite{DayaBay:2022orm}) confirms their quantitative consistency: all three expressions for $m_1$ converge to $16.94~\mathrm{meV}$. Crucially, the resulting predictions—$m_2 \simeq 19.00~\mathrm{meV}$, $m_3 \simeq 52.88~\mathrm{meV}$, $\sum m_\nu \simeq 88.82~\mathrm{meV}$, $m_\beta \simeq 19.06~\mathrm{meV}$, and $m_{\beta\beta} \in [4.53, 18.43]~\mathrm{meV}$ ($1\sigma$)—agree with Ref.~\cite{Saad2026} and render the framework directly falsifiable across multiple experimental frontiers: while $\Delta m_{31}^2 / \Delta m_{21}^2 = (1 + \sqrt{2})^4$ already serves as an accurate analytical approximation in phenomenological applications~\cite{Alikhanov:2026jmw,Alikhanov2026b,Strumia2026,Saad2026,Meloni:2026weh}, upcoming precision oscillation measurements at JUNO, DUNE, and Hyper-Kamiokande will test whether this exact silver-ratio relation holds beyond current sub-percent accuracy, and cosmological surveys such as DESI, Euclid, and CMB-S4 will probe $\sum m_\nu \simeq 88.82~\mathrm{meV}$. At the same time, tonne-scale $0\nu\beta\beta$-decay searches (such as LEGEND-1000 and nEXO) will begin testing the upper portion of the predicted $m_{\beta\beta}$ interval near $10\text{--}18~\mathrm{meV}$, while the lower bound $m_{\beta\beta} \gtrsim 4.5~\mathrm{meV}$ and the kinematic mass $m_\beta \simeq 19.06~\mathrm{meV}$ provide sharp, long-term benchmarks for future beyond-tonne-scale $0\nu\beta\beta$ and next-generation cyclotron-radiation $\beta$-decay experiments.

More broadly, our analysis illustrates how an underlying algebraic constraint lifts the well-known oscillation degeneracy that ordinarily leaves $m_1$ undetermined. Whenever a symmetry reduces the three neutrino mass eigenvalues to two or fewer independent degrees of freedom, oscillation splittings alone suffice to reconstruct the absolute mass scale; in the present single-scale spectrum, the system is overconstrained, turning precision oscillation measurements into direct tests of the mass texture itself. Looking ahead, it is intriguing to speculate that relations of the form~$m_1 = a\,\Delta_+$, with $a$ a simple algebraic number fixed by discrete symmetries (such as $a = 1/\sqrt{12}$ here), may point toward a broader quantization principle in which the neutrino mass scale takes values from a countable discrete set rather than varying continuously.


\acknowledgments
The author has benefited from valuable discussions and correspondence with many colleagues.

\bibliographystyle{JHEP}
\bibliography{refs}
\end{document}